\documentclass[11pt]{article}
\usepackage[a4paper,margin=1in]{geometry}
\usepackage{amsmath,amssymb,amsthm}
\usepackage{graphicx}
\usepackage[hidelinks]{hyperref}

\newtheorem{proposition}{Proposition}
\newtheorem{corollary}{Corollary}

\theoremstyle{definition}
\newtheorem{definition}{Definition}
\theoremstyle{remark}
\newtheorem{remark}{Remark}

\newcommand{\R}{\mathbb{R}}
\newcommand{\doop}{\mathrm{do}}

\title{Confounding and the Giffen Paradox}
\author{Siddhesh Desai\thanks{M.Tech.\ Student, Department of Electrical Engineering, Veermata Jijabai Technological Institute (VJTI), Mumbai, India, e-mail: skdesai\_m25@ee.vjti.ac.in}
\and Madhavi Parimi\thanks{Research Scholar, E-MC$^{2}$RC, VJTI, Mumbai, India.}
\and Navdeep Singh\thanks{IGI Research Chair Professor, E-MC$^{2}$RC, VJTI, Mumbai, India.}}
\date{}

\begin{document}
\maketitle
\begin{abstract}
Solvability is not reachability. A causal model with feedback can predict a unique outcome
after an intervention that the system itself never reaches. This paper applies a causal
framework for systems with feedback, developed in a companion paper by the same authors, to a
classic example: the market for a Giffen good, whose demand rises with its price. When supply
is free to respond, such a market can settle at its equilibrium. When a regulator fixes the
quantity supplied, the static model still predicts a unique price, but the market runs away
from it, whatever the speeds at which buyers, sellers and price adjust. Even without any
intervention, the free market can lose stability if supply responds too slowly compared with
demand, although its equilibrium does not change. Observational data add a second difficulty.
While the market settles, its feedback loop acts as a hidden common cause of price and
quantity, so a fitted price--quantity relation mixes supply and demand. This can make an
ordinary good look Giffen, but it cannot make a Giffen good look ordinary. An instrument that
shifts only supply recovers the true demand response, and the confounding grows sharply as
the market approaches the loss of stability. Confounding does not cause the paradox. It hides
the direction of the demand response, which is what decides whether fixing supply leads
anywhere.
\end{abstract}

\section{Orientation}

A Giffen good is one whose demand curve slopes upward: when its price rises, people buy
more of it. The textbook story is a staple food in a poor household. A higher price makes
the household poorer, it drops the more expensive foods, and it ends up buying more of the
staple. Whether such goods exist in the wild is an empirical question we leave alone. The
question here is what a model with an upward-sloping demand curve predicts, and when those
predictions can be trusted.

Take a market in which supply is free to respond to price. If the price rises, producers
supply more, demand also rises (the good is Giffen), and the price moves according to which
of the two rose more. If supply responds more strongly, excess supply pulls the price back
down, and the market settles. Now suppose a regulator fixes the quantity supplied. The
equilibrium equations still have a solution: there is a price at which demand equals the
fixed supply. But the only feedback left is the Giffen one. A small rise in price raises
demand, excess demand raises the price further, and the market runs away from the
equilibrium it was supposed to find. The equilibrium exists. Nothing reaches it.

Samuelson called the general version of this the correspondence principle: a comparative
static result means something only at an equilibrium that the dynamics can
reach~\cite{Sam47,Fis70}. Causal models with feedback have the same issue. A cyclic
structural causal model is usually read at equilibrium, and the intervened model has a well-defined,
unique equilibrium when its equations are uniquely solvable~\cite{BFPM21}. The companion
paper~\cite{DPS26} calls this condition Regime~2a and adds a stronger one, Regime~2b, in
which the settled response also attracts. Regime~2a says where a feedback loop would settle.
Regime~2b says that it does.

A ball on a ridge is the picture to keep in mind. It can balance there, so the ridge top is
an equilibrium, and a static model will report it. Any push sends the ball down one side or
the other. A ball at the bottom of a valley is also an equilibrium, and pushes bring it back.
Regime~2a cannot tell the two apart. Regime~2b can.

There is a second difficulty, and it comes before any intervention. How would anyone know
that a good is Giffen? From data: prices and quantities recorded while the market runs. But
the market is a feedback loop. Shocks to demand move both price and quantity, and so do
shocks to supply, so the two move together for reasons that have nothing to do with the
demand curve alone. In causal language the running loop is a hidden common cause of price and
quantity. If demand shocks dominate, the data trace out the supply curve, which slopes
upward, and an ordinary good can look Giffen.

This paper is an application of the companion paper~\cite{DPS26}, which develops a causal
framework for dynamical and engineered systems with feedback. We use its distinction between
Regime~2a and Regime~2b, and its account of the confounding induced by a running cycle, to
analyse a supply--demand--price market. The results below are derived within that framework.

Most of the economic ingredients are old. The correspondence principle is
Samuelson's~\cite{Sam47}; stability under every set of adjustment rates goes back to Metzler
and to Arrow and McManus~\cite{Met45,AM58}; and the fact that a fitted price--quantity curve
mixes supply and demand is Working's~\cite{Wor27}, made formal by Haavelmo~\cite{Haa43}. The
paper is written for readers of causal models with feedback. The supply--demand--price market
is a standard example of a cyclic structural causal model, used for instance
in~\cite[Suppl., Examples~D.2--D.3]{BFPM21}, and the question here
is what that example says about the condition under which such models license interventions.
Our answer is that unique solvability is not enough, and the market shows why with economics
that any reader can check.

The paper makes four points.
\begin{enumerate}
\item For a linear cyclic model adjusted at positive but otherwise arbitrary rates, the sign
of $\det(I-M)$ is a test that the rates cannot change: if the determinant is negative, no
choice of rates makes the equilibrium attract (Section~\ref{sec:sign}).
\item Fixing supply in a Giffen market leaves a model with a negative determinant. The
post-intervention price exists, it is unique, and it is a saddle for every choice of rates
(Section~\ref{sec:intervention}).
\item The free Giffen market is in Regime~2b for some rates and not others. When supply is
slow compared with demand, the market goes through a Hopf crossing. The equilibrium and its
determinant do not change there; only attraction is lost (Section~\ref{sec:free}).
\item Inside Regime~2b the market cycle confounds price and quantity. Least squares can make
an ordinary good look Giffen, an instrument that shifts supply corrects it, and the
confounding grows without bound near the Hopf crossing (Section~\ref{sec:confounding}).
\end{enumerate}
The first two points make the paradox precise: the Giffen paradox is the gap between
Regime~2a and Regime~2b opened by an intervention. The third shows that the gap can also
open without any intervention, through the clock alone. The fourth explains why the paradox
is hard to see in data: confounding hides the sign of the demand slope, and that sign is what
decides whether fixing supply leads anywhere. Confounding does not cause the paradox. It
disguises the quantity that does.

\section{Setting}\label{sec:setting}

\subsection{Cyclic models and clocks}

Take a linear cyclic structural causal model on $x\in\R^n$,
\begin{equation}\label{eq:scm}
x = Mx + c, \qquad\text{equivalently}\qquad (I-M)x = c .
\end{equation}
A \emph{clock} is a matrix $H=\mathrm{diag}(h_1,\dots,h_n)$ with every $h_i>0$. It assigns
each variable its own rate of adjustment towards the value its structural equation demands:
\begin{equation}\label{eq:clock}
\dot x = H\bigl(Mx + c - x\bigr) = -H(I-M)\,x + Hc .
\end{equation}
The equilibria of \eqref{eq:clock} are exactly the solutions of \eqref{eq:scm}, whatever
the clock. The Jacobian does not depend on the equilibrium:
\begin{equation}\label{eq:jac}
J(H) = -H(I-M).
\end{equation}

\subsection{The two regimes}

In the notation of~\cite{DPS26}, the fast block has drift matrix $A = J(H)$ and is driven by
$c$. Definitions~1 and~2 of~\cite{DPS26} then read as follows.

\begin{definition}[Regime 2a]\label{def:2a}
Model \eqref{eq:scm} is in Regime~2a if $\det(I-M)\neq 0$. Its unique equilibrium is
$x^\star=(I-M)^{-1}c$.
\end{definition}

\begin{definition}[Regime 2b]\label{def:2b}
Model \eqref{eq:scm} with clock $H$ is in Regime~2b if $J(H)$ is Hurwitz. It is in
Regime~2b \emph{for every clock} if $J(H)$ is Hurwitz for every positive diagonal $H$.
\end{definition}

Since $\det J(H) = (-1)^n \det H \det(I-M)$ and $\det H>0$, Regime~2a does not depend on the
clock. Regime~2b does. Regime~2b for every clock is the classical notion of
$D$-stability of $M-I$, which Arrow and McManus introduced for exactly this kind of market
adjustment~\cite{AM58}, following Metzler's work on the stability of multiple
markets~\cite{Met45}. Regime~2b implies Regime~2a and not conversely~\cite[Prop.~1]{DPS26}.

An intervention $\doop(x_i = v)$ deletes the $i$th equation and holds $x_i$ at $v$. We call
it \emph{statically admissible} when the intervened model is in Regime~2a, and
\emph{dynamically admissible} under a clock when the intervened model is in Regime~2b under
that clock. This is the distinction drawn in~\cite[Sec.~6.6]{DPS26}: intervening on a
variable inside a cycle changes the drift matrix and can move the model into a different
regime.

\section{The sign test}\label{sec:sign}

\begin{proposition}[Sign test]\label{prop:sign}
If model \eqref{eq:scm} is in Regime~2b for some positive diagonal clock $H$, then
$\det(I-M) > 0$. If $\det(I-M)<0$, then for every positive diagonal clock $J(H)$ has an odd
number of positive real eigenvalues, so $x^\star$ is unstable. In dimension~$2$ it is a
saddle for every clock.
\end{proposition}

\begin{proof}
For a real matrix, complex eigenvalues come in conjugate pairs whose product is positive, so
$\operatorname{sign}\det J = (-1)^{m}$, where $m$ is the number of negative real
eigenvalues (with multiplicity) and $\det J \neq 0$ is assumed. If $J(H)$ is Hurwitz, all $r$
real eigenvalues are negative, and $r\equiv n \pmod 2$, so $\operatorname{sign}\det J(H) =
(-1)^n$. From $\det J(H) = (-1)^n\det H\det(I-M)$ and $\det H>0$ we get $\det(I-M)>0$.

If $\det(I-M)<0$, then $\operatorname{sign}\det J(H) = (-1)^{n+1}$ for every clock. Hence $m$
and $r$ have opposite parity, and the number $r-m$ of positive real eigenvalues is odd. In
dimension~$2$ this means one positive and one negative eigenvalue.
\end{proof}

Non-vanishing of $\det(I-M)$ is the boundary of solvability. Its sign is a boundary of
attraction that holds for every clock. The sign test is necessary in every dimension. For
$n\ge 3$ it is not sufficient: the remaining Routh--Hurwitz conditions involve the rates and
can fail for some clocks, as Section~\ref{sec:free} shows.

The sign test is the correspondence principle in determinant form. By Cramer's rule,
\begin{equation}\label{eq:cramer}
\frac{\partial x_i^\star}{\partial c_j} = \frac{C_{ji}}{\det(I-M)},
\end{equation}
where $C_{ji}$ is the $(j,i)$ cofactor of $I-M$. The cofactors are fixed by the structure of
the model. Proposition~\ref{prop:sign} fixes the sign of the denominator at any equilibrium
that some clock can reach. So the signs of all comparative statics at a reachable equilibrium
are the signs of the cofactors. A comparative static with the ``wrong'' sign can only come
from an equilibrium with $\det(I-M)<0$, which no clock reaches.

\section{The market}\label{sec:market}

\subsection{Encoding}

Let $X_D$ be quantity demanded, $X_S$ quantity supplied and $P$ the price. Linear demand and
supply schedules and a clearing equation written as a self-cycle, as in the equilibrium
causal model of a price--quantity market in~\cite{BFPM21}, give
\begin{equation}\label{eq:market}
X_D = -\beta_D P + \epsilon_D,\qquad
X_S = \beta_S P + \epsilon_S,\qquad
P = P + \kappa (X_D - X_S),
\end{equation}
with $\kappa>0$. An ordinary good has $\beta_D>0$. A Giffen good has $\beta_D<0$: demand
rises with price. In the order $(X_D,X_S,P)$,
\begin{equation}\label{eq:M}
M=\begin{pmatrix} 0&0&-\beta_D\\ 0&0&\beta_S\\ \kappa&-\kappa&1\end{pmatrix},\qquad
c=\begin{pmatrix}\epsilon_D\\ \epsilon_S\\ 0\end{pmatrix},\qquad
I-M=\begin{pmatrix} 1&0&\beta_D\\ 0&1&-\beta_S\\ -\kappa&\kappa&0\end{pmatrix}.
\end{equation}
At a fixed point the third equation forces $X_D=X_S$, which is market clearing. Expanding
along the first row,
\begin{equation}\label{eq:det3}
\det(I-M) = \kappa\beta_S + \kappa\beta_D = \kappa\beta,\qquad \beta := \beta_D+\beta_S .
\end{equation}
When $\beta\neq 0$ the market is in Regime~2a and
\begin{equation}\label{eq:eq3}
P^\star = \frac{\epsilon_D-\epsilon_S}{\beta},\qquad
X_D^\star = X_S^\star = \epsilon_D - \beta_D P^\star .
\end{equation}
The gain $\kappa$ cancels from the equilibrium. The static model cannot see it; for the
clock it is part of the speed at which price clears the market. The comparative statics
$\partial P^\star/\partial\epsilon_S = -1/\beta$ and $\partial P^\star/\partial\epsilon_D =
1/\beta$ have their usual signs whenever $\beta>0$, Giffen or not.

\subsection{The free market}\label{sec:free}

For an ordinary good, $\beta>0$ automatically. For a Giffen good, $\beta>0$ means that supply
responds to price more strongly than Giffen demand does. By Proposition~\ref{prop:sign} this
is necessary for Regime~2b under any clock. The full condition is the following.

\begin{proposition}[Regime 2b of the free market]\label{prop:free}
With clock $H=\mathrm{diag}(h_D,h_S,h_P)$, the market \eqref{eq:market} is in Regime~2b if
and only if $\beta>0$ and
\begin{equation}\label{eq:rh}
(h_D+h_S)\,h_D h_S + h_P\kappa\,\bigl(h_D^2\beta_D + h_S^2\beta_S\bigr) > 0 .
\end{equation}
\end{proposition}

\begin{proof}
The characteristic polynomial of $J(H)$ is $\lambda^3+a_2\lambda^2+a_1\lambda+a_0$ with
\[
a_2 = h_D+h_S,\qquad
a_1 = h_Dh_S + h_P\kappa\,(h_D\beta_D + h_S\beta_S),\qquad
a_0 = h_Dh_Sh_P\kappa\,\beta .
\]
By the Routh--Hurwitz criterion the cubic is Hurwitz if and only if $a_2>0$, $a_0>0$ and
$a_2a_1>a_0$. The first always holds, the second is $\beta>0$, and direct expansion gives
$a_2a_1-a_0 = (h_D+h_S)h_Dh_S + h_P\kappa(h_D^2\beta_D + h_S^2\beta_S)$.
\end{proof}

\begin{corollary}\label{cor:free}
\begin{enumerate}
\item[(i)] An ordinary market ($\beta_D,\beta_S\ge 0$, $\beta>0$) is in Regime~2b for every
clock.
\item[(ii)] A Giffen market with $\beta>0$ is in Regime~2b for every $h_P$ when
$h_S/h_D \ge \sqrt{|\beta_D|/\beta_S}$. When $h_S/h_D < \sqrt{|\beta_D|/\beta_S}$, condition
\eqref{eq:rh} fails for large enough $h_P\kappa$.
\item[(iii)] Where \eqref{eq:rh} becomes an equality with $\beta>0$, $J(H)$ has a pair of
eigenvalues $\pm j\sqrt{a_1}$ with $a_1=a_0/a_2>0$. This is a Hopf crossing. The determinant
$\det(I-M)=\kappa\beta$ and the equilibrium \eqref{eq:eq3} are unchanged through it.
\end{enumerate}
\end{corollary}

\begin{proof}
(i) Every term of \eqref{eq:rh} is non-negative and the first is positive. (ii) If
$h_S^2\beta_S\ge h_D^2|\beta_D|$, the bracket in \eqref{eq:rh} is non-negative. Otherwise it
is negative and the left side of \eqref{eq:rh} decreases without bound in $h_P\kappa$.
(iii) At $a_2a_1=a_0$ the cubic factors as $(\lambda+a_2)(\lambda^2+a_1)$.
\end{proof}

Part~(iii) is the exit from Regime~2b that keeps Regime~2a, described in
\cite[Prop.~4 and Sec.~6.3]{DPS26}. A static model of the free Giffen market sees nothing at
the crossing: the equilibrium, the comparative statics and the sign of the determinant are all
unchanged. What changes is whether the market settles. An ordinary market cannot leave
Regime~2b this way, whatever the rates.

The reduction often used in textbooks is the limit in which quantities adjust much faster
than price. If $X_D$ and $X_S$ sit on their schedules, excess demand is
$\epsilon_D-\epsilon_S-\beta P$ and the price equation becomes
\begin{equation}\label{eq:qfirst}
\dot P = h_P\kappa\,(\epsilon_D-\epsilon_S-\beta P),
\end{equation}
with eigenvalue $-h_P\kappa\beta$. It is stable exactly when $\beta>0$, for every $h_P$.
This agrees with Proposition~\ref{prop:free}: with $h_D,h_S\to\infty$ at a fixed ratio, the
cubic term in \eqref{eq:rh} dominates. The reduction hides the Hopf crossing because it
assumes away the relative speed of supply and demand, which is what drives it.

\begin{remark}[Discrete clocks]
The unit-step map $P^+ = (1-h\beta)P + h(\epsilon_D-\epsilon_S)$ is a different model. It
is in Regime~2b only for $0<h\beta<2$, because a large step overshoots; at $h\beta=2$ it
leaves through a flip~\cite[Sec.~6.3]{DPS26}. That bound depends on the rate and is not the
sign test. The continuous clock \eqref{eq:clock} has no such upper bound on $h_P$ in the
quantity-first limit.
\end{remark}

\subsection{The intervention that fixes supply}\label{sec:intervention}

Apply $\doop(X_S=s')$. The remaining variables are $(X_D,P)$, with
\begin{equation}\label{eq:post}
X_D = -\beta_D P + \epsilon_D,\qquad P = P + \kappa(X_D - s').
\end{equation}
The post-intervention matrices are
\begin{equation}\label{eq:Mpost}
M_{\{D,P\}}=\begin{pmatrix}0&-\beta_D\\ \kappa&1\end{pmatrix},\qquad
I-M_{\{D,P\}}=\begin{pmatrix}1&\beta_D\\ -\kappa&0\end{pmatrix},\qquad
\det(I-M_{\{D,P\}}) = \kappa\beta_D .
\end{equation}
The static post-intervention value in Proposition~\ref{prop:post} is the counterfactual already
computed for this market in~\cite[Suppl., Example~D.3]{BFPM21}, where demand is written with
the opposite sign convention; what is new here is whether the market can reach it.

\begin{proposition}[Fixing supply]\label{prop:post}
Let $\beta_D\neq 0$. The intervened model \eqref{eq:post} is in Regime~2a, with
\begin{equation}\label{eq:Ppost}
X_D' = s',\qquad P' = \frac{\epsilon_D - s'}{\beta_D} = P^\star - \frac{s'-X_S^\star}{\beta_D}.
\end{equation}
If $\beta_D>0$ it is in Regime~2b for every clock. If $\beta_D<0$ it is in Regime~2b for no
clock: $(X_D',P')$ is a saddle for every $h_D,h_P>0$.
\end{proposition}

\begin{proof}
Clearing forces $X_D=s'$ and the demand schedule gives $P'$; the second form uses
$X_S^\star=\epsilon_D-\beta_DP^\star$. With rates $h_D,h_P$,
\[
J=\begin{pmatrix}-h_D & -h_D\beta_D\\ h_P\kappa & 0\end{pmatrix},\qquad
\operatorname{tr}J = -h_D<0,\qquad \det J = h_Dh_P\kappa\beta_D .
\]
A real $2\times2$ matrix with negative trace is Hurwitz if and only if its determinant is
positive. If $\beta_D<0$ the determinant is negative, which is Proposition~\ref{prop:sign}
in dimension~$2$.
\end{proof}

For a Giffen good the intervention is statically admissible and dynamically inadmissible,
and no choice of rates changes this. The stable manifold of the saddle is a line, so almost
every initial condition runs away. The comparative static
$\partial P'/\partial s' = -1/\beta_D$ is positive: restricting supply lowers the static
price. By \eqref{eq:cramer}, that wrong-way sign and the negative determinant are the same
fact.

The geometry is worth stating in the language of normally attracting invariant
manifolds~\cite{Fen79,DPS26}. In the plane $(X_D,P)$ the demand schedule
$X_D = -\beta_D P+\epsilon_D$ is an invariant line when $h_D$ is large, and it attracts in
the normal direction at a rate of about $h_D$. The instability is in the tangential dynamics. On
the schedule the price obeys
\begin{equation}\label{eq:repeller}
\dot P = h_P\kappa\,(\epsilon_D - s' - \beta_D P) = -h_P\kappa\beta_D\,(P - P'),
\end{equation}
whose eigenvalue $-h_P\kappa\beta_D$ is positive for a Giffen good. In the price-only
reduction $P'$ is therefore a repeller. In the full two-variable system it is a saddle: one
attracting direction across the schedule, one repelling direction along it. Normal attraction
of the schedule does not help. Regime~2b requires attraction of the equilibrium of the whole
intervened cycle, and that fails along the schedule.

\subsection{What the paradox is}

Demand theory does have an equilibrium here, so the paradox is not that one is missing. The
free market can be in Regime~2b when $\beta>0$ and the clock satisfies \eqref{eq:rh}, and
the post-intervention price \eqref{eq:Ppost} exists and is unique. The paradox is that fixing
supply removes the feedback that kept the market stable. While supply is free, a rise in price
raises supply and pulls the price back, and the Giffen response of demand is the weaker of the
two loops. Once supply is fixed, Giffen demand is the only loop left. The static
counterfactual ignores that loop. The sign of $\det(I-M_{\{D,P\}})=\kappa\beta_D$ detects it.

This is the non-commutation of equilibration and intervention that Dash identified~\cite{Dash05},
with a certificate that does not depend on the rates. It is also a direct instance of the
warning in~\cite[Sec.~6.6]{DPS26}: clamping a variable inside a cycle changes the drift
matrix, and the intervened block must be checked for Regime~2b again.

A reduced two-variable toy, with $q=\beta p$ and clearing $p = q+c$, has
$\det(I-M)=1-\beta$ and becomes a saddle for $\beta>1$. That threshold belongs to the toy. In
the three-variable market the criterion that does not depend on rates is the sign of
$\kappa\beta_D$ after $\doop(X_S=s')$, not a bound on a single reduced-form slope.

\section{Confounding: how a market can look Giffen}\label{sec:confounding}

The previous section assumed that the slopes $\beta_D$ and $\beta_S$ are known. In practice
the evidence that a good is Giffen comes from observed prices and quantities, recorded while
the market cycle is running. In~\cite{DPS26} a running cycle in Regime~2b leaves a bidirected
edge between the variables it touches. Here that edge joins price and quantity, and it
biases what the data say about the demand slope.

\subsection{The equilibrium slope}

Suppose the shocks vary from period to period, independently, with
$\operatorname{Var}\epsilon_D=\sigma_D^2$ and $\operatorname{Var}\epsilon_S=\sigma_S^2$, and
that each period is observed at its equilibrium \eqref{eq:eq3}. The following is the
classical simultaneity bias of Working and Haavelmo, restated in the present notation so that
its sign can be compared with the determinants of Section~\ref{sec:market}.

\begin{proposition}[Working's mixture~\cite{Wor27,Haa43}]\label{prop:ols}
Let $\beta>0$. The least-squares slope of quantity on price across equilibria is
\begin{equation}\label{eq:ols}
b_{\mathrm{LS}} = \frac{\operatorname{Cov}(X_D^\star,P^\star)}{\operatorname{Var}P^\star}
= \frac{\beta_S\sigma_D^2-\beta_D\sigma_S^2}{\sigma_D^2+\sigma_S^2},
\end{equation}
while the causal slope of demand, the effect on $X_D$ of $\doop(P=p)$, is $-\beta_D$.
\end{proposition}

\begin{proof}
From \eqref{eq:eq3}, $P^\star=(\epsilon_D-\epsilon_S)/\beta$ and
$X_D^\star=\epsilon_D-\beta_DP^\star$. Hence $\operatorname{Var}P^\star =
(\sigma_D^2+\sigma_S^2)/\beta^2$ and $\operatorname{Cov}(X_D^\star,P^\star) =
\sigma_D^2/\beta - \beta_D\operatorname{Var}P^\star$. Dividing and using
$\beta=\beta_D+\beta_S$ gives \eqref{eq:ols}. Setting $P=p$ in the demand equation gives
$X_D=-\beta_Dp+\epsilon_D$.
\end{proof}

The slope \eqref{eq:ols} is a weighted average of the supply slope $\beta_S$ and the demand
slope $-\beta_D$, with weights set by which shocks dominate. When only demand moves
($\sigma_S=0$), the data trace the supply curve; when only supply moves ($\sigma_D=0$), they
trace the demand curve. The gap between $b_{\mathrm{LS}}$ and $-\beta_D$ is the induced
confounding of the market cycle seen from the estimator's side~\cite[Prop.~6]{DPS26}.

Part~(i) of the next statement is Working's observation applied to a Giffen reading; part~(ii)
follows from the same formula.

\begin{corollary}[False Giffen readings]\label{cor:fake}
Let $\beta_S>0$.
\begin{enumerate}
\item[(i)] An ordinary good ($\beta_D>0$) shows an upward-sloping fit, $b_{\mathrm{LS}}>0$,
whenever $\beta_S\sigma_D^2>\beta_D\sigma_S^2$.
\item[(ii)] A Giffen good ($\beta_D<0$) always shows $b_{\mathrm{LS}}>0$.
\end{enumerate}
In this model, confounding can make an ordinary good look Giffen. It cannot make a Giffen
good look ordinary.
\end{corollary}

\begin{proof}
Read off the sign of the numerator of \eqref{eq:ols}. For $\beta_D<0$ both of its terms are
non-negative and they are not both zero.
\end{proof}

An upward-sloping cloud of price--quantity data is therefore no evidence of a Giffen good
unless the supply shocks are known to dominate. Figure~\ref{fig:confound} (left) shows an
ordinary good with $\beta_D=\beta_S=1$ and $\sigma_D=2$, $\sigma_S=1$. The true demand slope
is $-1$ and \eqref{eq:ols} gives $b_{\mathrm{LS}}=+0.6$.

\subsection{The clocked market}

The equilibrium calculation treats each period as settled. With a clock, the market is never
quite at equilibrium, and the observed covariance is the stationary covariance of
\eqref{eq:clock} driven by the shocks. That covariance exists only in Regime~2b. Model each
shock as an Ornstein--Uhlenbeck process with rate $\theta$,
\[
\epsilon_D = \bar\epsilon_D + u_D,\qquad
du_D = -\theta u_D\,dt + \sqrt{2\theta}\,\sigma_D\,dw_D,
\]
and likewise for $\epsilon_S$. Appending $u_D,u_S$ to the state gives a linear system whose
stationary covariance solves a Lyapunov equation, as in~\cite[Sec.~6.1]{DPS26}. For the
ordinary good above with $H=I$, the least-squares slope of $X_D$ on $P$ is $0.375$,
$0.548$, $0.594$ and $0.599$ at $\theta=1$, $0.1$, $0.01$ and $0.001$. Monte Carlo runs at
$\theta=0.01$ give $0.57$ to $0.60$. As the shocks slow down relative to the market, the slope
tends to the equilibrium value \eqref{eq:ols}. This is condensation at finite time-scale
separation~\cite[Sec.~7]{DPS26}: the market can be read at equilibrium only to the extent that
its shocks are slow compared with its own decay rate.

\subsection{The instrument}

The cure is the standard one: a variable that moves supply and is independent of the demand
shock~\cite[Prop.~6]{DPS26}. In the clocked market the instrumental-variable estimate has a
closed form.

\begin{proposition}[Instrument]\label{prop:iv}
Let the market with clock $H$ be in Regime~2b, and let the supply shock contain a component
$\gamma Z$, where $Z$ is an Ornstein--Uhlenbeck process with rate $\theta$, independent of the
demand shock. If $\operatorname{Cov}(P,Z)\neq0$, then in the stationary state
\begin{equation}\label{eq:iv}
\frac{\operatorname{Cov}(X_D,Z)}{\operatorname{Cov}(P,Z)} = -\beta_D\,\frac{h_D}{h_D+\theta}.
\end{equation}
\end{proposition}

\begin{proof}
The quantity $X_D$ has no diffusion term, so by It\^o's rule
$d(X_DZ)=Z\,dX_D+X_D\,dZ$ with no correction. Take expectations in the stationary state,
where $d\,\mathbb{E}[X_DZ]/dt=0$, and use $\mathbb{E}[u_DZ]=0$:
\[
0 = h_D\bigl(-\beta_D\operatorname{Cov}(P,Z)-\operatorname{Cov}(X_D,Z)\bigr)
- \theta\operatorname{Cov}(X_D,Z).
\]
Solve for the ratio.
\end{proof}

For a slow instrument the estimate tends to $-\beta_D$, and its relative error is $\theta/h_D$
for every clock in Regime~2b, the same lag form as in~\cite[Example~4]{DPS26}. For the
ordinary good above, with $\gamma=1$ and a unit-variance $Z$, the instrument gives $-0.500$,
$-0.909$, $-0.990$ and $-0.999$ at $\theta=1$, $0.1$, $0.01$ and $0.001$, while least squares
stays positive, between $0.21$ and $0.33$.

\subsection{Confounding near the Hopf crossing}

\begin{figure}[t]
\centering
\includegraphics[width=\textwidth]{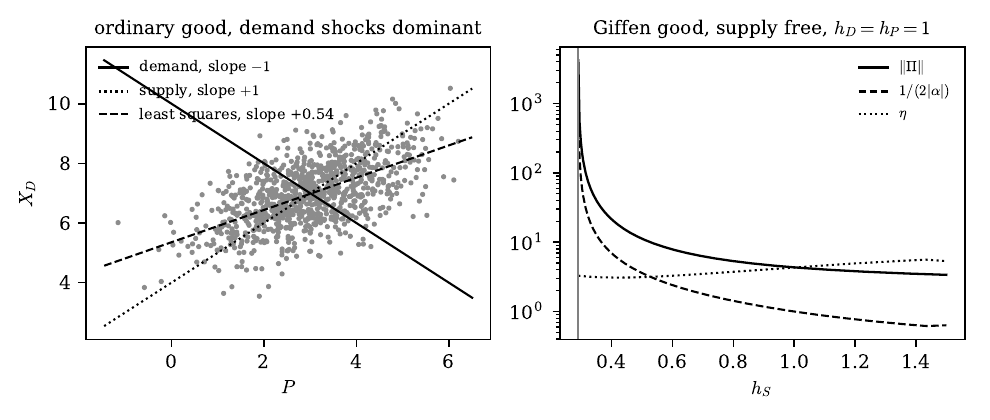}
\caption{Left: an ordinary good ($\beta_D=\beta_S=1$) with demand shocks dominant
($\sigma_D=2$, $\sigma_S=1$, $\theta=0.01$, $H=I$), sampled every $200$ time units from a
simulation of length $2\times10^5$. The fitted line slopes upwards although the demand curve
slopes downwards; this sample gives $0.54$ against the stationary value $0.594$. Right: the
confounding gain of the free Giffen market and its two factors as supply slows towards the
Hopf point (vertical line).}
\label{fig:confound}
\end{figure}

The confounding gain $\|\Pi\|=\eta/(2|\alpha|)$ of~\cite[Def.~4]{DPS26} measures how strongly
the market cycle spreads its disturbances into price and quantity. For the free Giffen market
with $\beta_D=-1/2$, $\beta_S=3/2$, $h_D=h_P=1$, unit white noise on each state and the
identity metric, slowing supply towards the Hopf point $h_S^\star=(\sqrt6-1)/5$ gives:
\begin{center}
\begin{tabular}{ccccc}
$h_S$ & $\alpha$ & $1/(2|\alpha|)$ & $\eta$ & $\|\Pi\|$\\ \hline
$1.0$ & $-0.500$ & $1.00$ & $4.33$ & $4.33$\\
$0.5$ & $-0.139$ & $3.59$ & $3.13$ & $11.2$\\
$0.35$ & $-0.039$ & $12.8$ & $3.13$ & $40.0$\\
$0.30$ & $-0.0066$ & $76.2$ & $3.25$ & $248$\\
$0.291$ & $-0.0007$ & $700$ & $3.28$ & $2297$
\end{tabular}
\end{center}
The growth is all in the slowing factor $1/(2|\alpha|)$; the non-normality factor $\eta$
stays near $3$. With slow shocks ($\theta=0.01$, $\sigma_D=\sigma_S=1$) the variance of the
price rises from $2.0$ at $h_S=1$ to $32$ at $h_S=0.291$, while the equilibrium, the
determinant and the slope \eqref{eq:ols} do not change. An ordinary good with the same clock
has $\|\Pi\|=3.4$. The induced edges between price and quantity are therefore an early
warning of the Hopf crossing (Figure~\ref{fig:confound}, right), in the sense
of~\cite[Sec.~10]{DPS26}: they grow before the market starts to oscillate, and a model built
on equilibria sees nothing.

\subsection{Three effects of one cycle}

The market cycle acts on a Giffen analysis in three different ways, and they belong to
different regimes.
\begin{center}
\begin{tabular}{p{0.2\textwidth}p{0.17\textwidth}p{0.3\textwidth}p{0.23\textwidth}}
Effect & Regime & What goes wrong & Diagnostic or remedy\\ \hline
Induced confounding & inside 2b & observed slope differs from $-\beta_D$; an ordinary good can
look Giffen & instrument that shifts supply only\\[2pt]
Hopf crossing of the free market & 2a, leaving 2b & fluctuations and confounding gain diverge
& condition \eqref{eq:rh}; growth of $\|\Pi\|$\\[2pt]
Fixing supply & 2a without 2b & counterfactual price exists but is a saddle & sign of
$\kappa\beta_D$
\end{tabular}
\end{center}
Two of them, induced confounding and the fixed-supply saddle, are linked through a single number. Whether $\doop(X_S=s')$ can be reached is
decided by the sign of $\beta_D$ (Proposition~\ref{prop:post}), and $-\beta_D$ is exactly the
causal slope that least squares fails to recover. For the ordinary good of
Figure~\ref{fig:confound}, a planner who read the demand slope off the data would infer
$\beta_D=-0.6$ and predict that fixing supply produces a runaway price. The true market goes
to the counterfactual without trouble. Confounding hides the very sign on which the
reachability of the intervention depends. Corollary~\ref{cor:fake} says the error runs in one
direction in this model: confounding can raise a false Giffen alarm but cannot hide a real
Giffen good.

\section{Two markets, one clock}\label{sec:numerics}

Both markets below use the clock $H=I$, clearing gain $\kappa=1$, and shocks $\epsilon_D=10$,
$\epsilon_S=4$. Only the demand slope differs. In both, the static counterfactual exists.
After $\doop(X_S=s')$ the remaining flow is
\begin{equation}\label{eq:postflow}
\dot X_D = -\beta_D P + \epsilon_D - X_D,\qquad \dot P = X_D - s' .
\end{equation}

\begin{figure}[t]
\centering
\includegraphics[width=\textwidth]{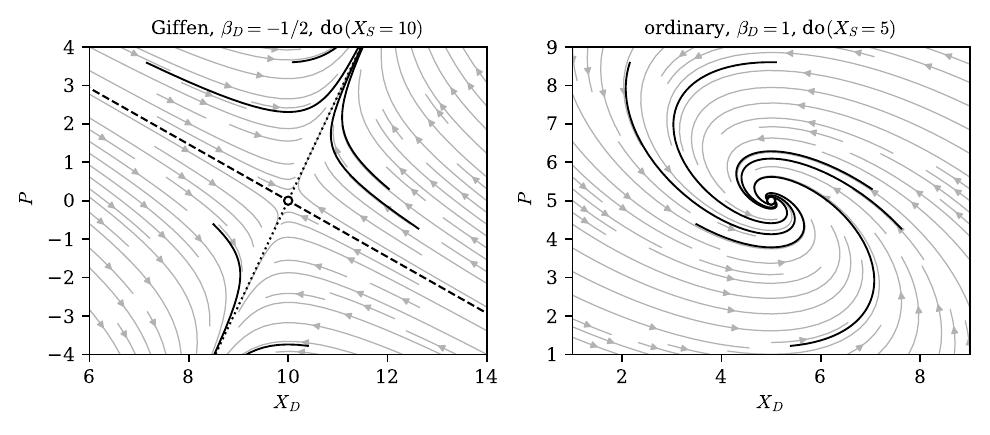}
\caption{Phase portraits of \eqref{eq:postflow} after fixing supply, with unit rates. Left:
Giffen good, $\doop(X_S=10)$. The equilibrium $(10,0)$ is a saddle; the dashed line is its
stable direction and the dotted line its unstable direction. Right: ordinary good,
$\doop(X_S=5)$. The equilibrium $(5,5)$ attracts.}
\label{fig:phase}
\end{figure}

\begin{figure}[t]
\centering
\includegraphics[width=\textwidth]{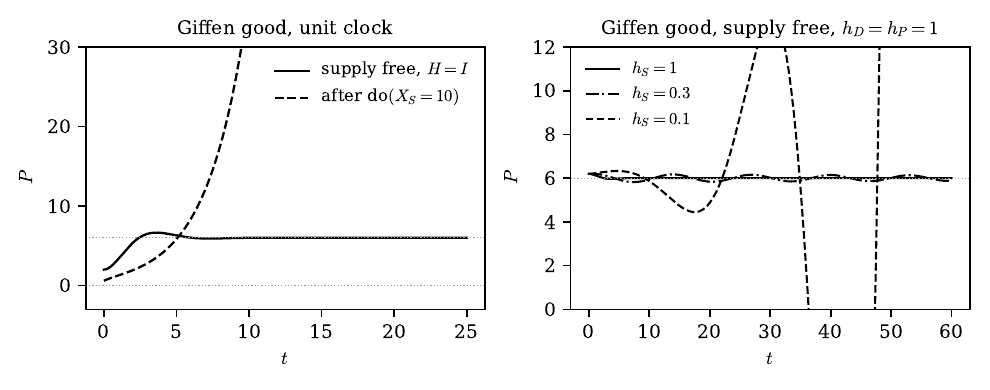}
\caption{Price trajectories for the Giffen good. Left: with supply free and $H=I$ the price
settles at $P^\star=6$; after $\doop(X_S=10)$, a start near the static counterfactual $P'=0$
diverges. Right: supply free, $h_D=h_P=1$, three supply rates. The equilibrium is the same in
all three; for $h_S=0.1$ the market has passed the Hopf crossing.}
\label{fig:traj}
\end{figure}

\paragraph{A Giffen good.} Take $\beta_D=-1/2$ and $\beta_S=3/2$. Then $\beta=1$,
$\det(I-M)=1$, $P^\star=6$ and $X_D^\star=X_S^\star=13$. Condition \eqref{eq:rh} reads
$2+1=3>0$, so with supply free the market is in Regime~2b, and from $(X_D,X_S,P)=(8,8,2)$, the
price settles at~$6$ (Figure~\ref{fig:traj}, left). Now fix supply below its free level,
$\doop(X_S=10)$. Clearing gives $X_D'=10$ and
\[
P' = \frac{10-10}{-1/2} = 0 = 6 - \frac{10-13}{-1/2}.
\]
Restricting supply lowers the static price from $6$ to $0$. The determinant is
$\det(I-M_{\{D,P\}}) = -1/2$, and with unit rates
\[
J=\begin{pmatrix}-1 & 1/2\\ 1 & 0\end{pmatrix},\qquad
\lambda = \tfrac{1}{2}\bigl(-1\pm\sqrt{3}\bigr)\approx -1.37,\ +0.37 .
\]
The point $(X_D,P)=(10,0)$ is a saddle (Figure~\ref{fig:phase}, left). A start at
$(10.8,\,0.6)$, already close to it, runs away; by $t=12$ the price is about $75$.

\paragraph{An ordinary good.} Take $\beta_D=\beta_S=1$. Then $P^\star=3$, $X_S^\star=7$ and
$\det(I-M)=2$. Fix supply at $5$: $P'=(10-5)/1=5$ and $\det(I-M_{\{D,P\}})=1$. Restricting
supply raises the price, as expected. The eigenvalues are $-\tfrac12\pm j\tfrac{\sqrt3}{2}$,
and the trajectory spirals into $(X_D,P)=(5,5)$ (Figure~\ref{fig:phase}, right). The intervention
is admissible both statically and dynamically.

The two interventions differ only in the sign of $\beta_D$. That sign is the sign of the
post-intervention determinant, and it decides whether the static counterfactual is a state the
market can reach.

\begin{figure}[t]
\centering
\includegraphics[width=0.5\textwidth]{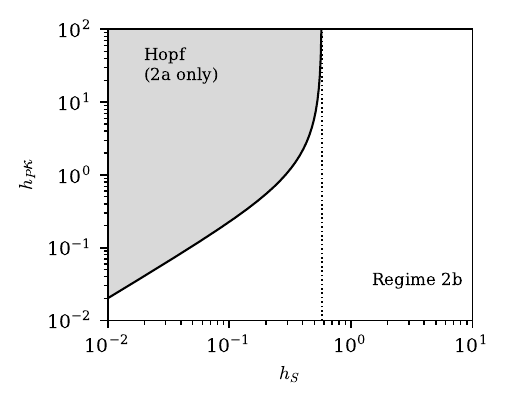}
\caption{Regime~2b region of the free Giffen market ($\beta_D=-1/2$, $\beta_S=3/2$, $h_D=1$).
White: condition \eqref{eq:rh} holds. Grey: the market is in Regime~2a only, having left
Regime~2b through a Hopf crossing (solid curve). Dotted: $h_S=\sqrt{|\beta_D|/\beta_S}$, to the
right of which every price speed is admissible.}
\label{fig:region}
\end{figure}

\paragraph{The free Giffen market under a slower supply.} Keep $\beta_D=-1/2$, $\beta_S=3/2$
and $h_D=h_P=1$, and slow supply down. Condition \eqref{eq:rh} becomes
$\tfrac52 h_S^2 + h_S - \tfrac12 > 0$, which fails for
$h_S < (\sqrt6-1)/5 \approx 0.290$. At $h_S=0.3$ the market still settles, slowly and with
oscillation; at $h_S=0.1$ it oscillates with growing amplitude (Figure~\ref{fig:traj}, right).
The equilibrium $P^\star=6$ and the determinant $\det(I-M)=1$ are the same in all three runs.
Figure~\ref{fig:region} shows the Regime~2b region of this market in the $(h_S,h_P\kappa)$
plane for $h_D=1$. To the right of $h_S=\sqrt{1/3}$, the market is in Regime~2b for every
price speed, as Corollary~\ref{cor:free}(ii) predicts.

\section{The clock is part of the model}\label{sec:clock}

A small example outside economics shows why the clock has to be counted as part of a causal
model with feedback. Two friends are each told to say the other's number,
\begin{equation}\label{eq:friends}
X_1 = X_2,\qquad X_2 = X_1 .
\end{equation}
Every common value is a solution and $\det(I-M)=0$, so the model is not even in Regime~2a.
The static equations do not choose an answer. The continuous clock does:
\[
\dot X_1 = h_1(X_2-X_1),\qquad \dot X_2 = h_2(X_1-X_2),\qquad h_i>0 .
\]
The difference $X_1-X_2$ decays at rate $h_1+h_2$, and $h_2X_1+h_1X_2$ is conserved, so the
friends meet at
\[
X_1 = X_2 = \frac{h_2X_1(0)+h_1X_2(0)}{h_1+h_2}.
\]
The slower friend's starting number carries the larger weight. With equal rates they meet at
the arithmetic mean. The simultaneous discrete update $X_1^+=X_2$, $X_2^+=X_1$ uses the same
equations and makes them swap forever. The equations are identical in the three cases; the
clock decides what happens.

The Giffen market makes the same point one level up. Regime~2a is a property of $M$. Whether
the free market settles can depend on the ratio $h_S/h_D$ (Corollary~\ref{cor:free}), and
whether a counterfactual can be reached is decided by a sign that no clock can change
(Proposition~\ref{prop:post}).

\section{Discussion}\label{sec:discussion}

The Giffen paradox fits into the framework of~\cite{DPS26} with nothing added. The market is
a cyclic block. Its equilibrium semantics, the condensed map $c\mapsto(I-M)^{-1}c$, is
Regime~2a content and is correct as far as it goes: it gives the right post-intervention
price. Whether the market goes there is Regime~2b content, and for a Giffen good with supply
fixed the answer is no under every clock. The point of~\cite[Sec.~9]{DPS26} that the dividing
line is attraction and not hyperbolicity applies directly: the post-intervention equilibrium
is hyperbolic, a saddle, and it is never observed.

Confounding sits on the other side of the same divide. The bidirected edge between price
and quantity is a Regime~2b object: it is computed from the stationary covariance, which
exists only while the market attracts. Confounding therefore cannot be what makes the fixed-supply
counterfactual unreachable, since at the saddle there is no stationary covariance to speak
of. Its role is epistemic. It distorts the estimate of $\beta_D$, and through it the
prediction of whether an intervention can be reached (Section~\ref{sec:confounding}).

The intervention matters as much as the good. Fixing price instead of supply, $\doop(P=p)$,
deletes the clearing equation and leaves demand and supply as two uncoupled first-order
equations with eigenvalues $-h_D$ and $-h_S$. That model is in Regime~2b for every clock and
every sign of $\beta_D$, and its demand response is $-\beta_D$ with no confounding. The
strongest field evidence for Giffen behaviour has exactly this form: Jensen and Miller set the
prices faced by poor households in Hunan and Gansu through randomised subsidies on rice and
wheat, and found Giffen behaviour for rice in Hunan~\cite{JM08}. In the terms of this paper
they intervened on price, the one variable whose clamping is safe, rather than inferring the
slope from market data, which Corollary~\ref{cor:fake} shows can mislead.

The results are derived for linear models. For nonlinear schedules they hold locally, at each equilibrium,
through the Jacobian, as in~\cite[Remark~1]{DPS26}. Away from the equilibrium a nonlinear
market can have other attractors, and a Giffen good with supply fixed may settle somewhere
else entirely; the linear analysis says only that it does not settle at $P'$.

\section{Conclusion}

The observational Giffen market can be stable when $\beta_D+\beta_S>0$, though for a Giffen
good this depends on the clock, and a slow supply response takes the market out of
Regime~2b through a Hopf crossing. Fixing supply leaves a unique static price with
a post-intervention determinant $\kappa\beta_D<0$, so that price is a saddle of every
two-dimensional clock and a repeller of the price-only reduction. The Giffen paradox is the
gap between Regime~2a and Regime~2b, and in determinant form the correspondence principle is
the sign test. Confounding is what makes the paradox hard to see. The market cycle, while it
attracts, induces a bidirected edge between price and quantity, and least squares returns a
mixture of the two schedules that can make an ordinary good look Giffen. An instrument that
shifts supply recovers $-\beta_D$, and with it the sign that decides whether fixing supply
leads anywhere.

\section*{Reproducibility}
The determinants, equilibria, characteristic polynomial and Routh--Hurwitz expression were
checked symbolically with SymPy. Trajectories, eigenvalues and the stability region were
computed with NumPy and SciPy; trajectories use an adaptive Runge--Kutta integrator with
maximum step $0.05$. The confounded slope \eqref{eq:ols} and the instrumental estimate
\eqref{eq:iv} were derived symbolically and checked against stationary covariances from
Lyapunov equations and against Euler--Maruyama simulations with step $0.05$. The scripts
accompany this paper.

\section*{Acknowledgment}
The authors used Claude (Anthropic) for editorial and verification assistance, including
symbolic and numerical checks of the stated results and language editing. The framework,
results and conclusions are the authors' own. All suggested material was reviewed and
verified by the authors, who take full responsibility for the content.

\end{document}